\documentclass[fleqn,10pt]{olplainarticle}

\usepackage{pdflscape}
\usepackage{tabularx}
\usepackage{booktabs}

\usepackage{bbding}

\usepackage{comment}

\usepackage{amsmath}
\usepackage{amssymb}

\usepackage{url}

\usepackage{pifont}
\newcommand{\cmark}{\ding{51}}

\DeclareMathOperator*{\E}{\mathbb{E}}
\DeclareMathOperator*{\argmin}{arg\,min}

\setcitestyle{numbers,square}

\title{Interpreting adversarial evidence in risk-based assurance of complex models}

\author[1, 2]{Domenic Di Francesco}
\author[1, 3]{Adam Sobey}
\author[1]{Christopher Nathan}

\affil[1]{Sustainability Mission, The Alan Turing Institute}
\affil[2]{CSML Research Group, Department of Civil Engineering, Cambridge University}
\affil[3]{Department of Engineering, Southampton University}


\begin{abstract}
Complex models, including deep neural networks, reinforcement learning policies, learned surrogates, large language models and other foundation models are increasingly deployed where their outputs have significant consequences: interpreting medical images, controlling vehicles, screening inspection data, or acting as agents that write and execute code. AI policy states what assurance of such models should achieve, but generally not how to demonstrate it. Adversarial methods, which deliberately search for conditions that cause failure, can provide part of this missing technical detail.

This paper makes two contributions. Firstly, it provides a review of methods within a single formulation, grouped into four families by the information they provide: finding, characterising, estimating and bounding failures. Secondly, it relates this information to the requirements of an assurance case: that risk (combining reliability and resilience analyses) is tolerable. 

Robustness, widely reported in scientific literature, is an insufficient measure for risk-based assurance, and evidence from an adversarial method is limited by its capability, analogously to how the value of inspection of a physical asset is limited by the performance of its sensing technology.  Explainability complements adversarial testing, by revealing structure that testing can then quantify. 

In a worked example of two competing models, it was demonstrated that a rank-ordering of competing models by robustness will not necessarily match their reliability ordering.
\end{abstract}

\begin{document}

\flushbottom
\maketitle
\thispagestyle{empty}

\section{Introduction} \label{sect:intro}

\subsection{Context}\label{sect:intro_context}

Failures of deployed complex models harm people, property and the environment \cite{MITAIRiskInitiative2025MITTracker}, and companies have already been held liable for outputs from models that they have developed or used \cite{OberlandesgerichtHamm2026Oberlandesgericht2026, U.S.DistrictCourtfortheSouthernDistrictofFlorida2026Benavides612, CivilResolutionTribunal2024MoffattCanada}. Insurers have begun to exclude losses arising from generative AI from standard policies, with specialist products accounting for model error rates \cite{Jia2025GenInsurance}.

\begin{figure}
    \centering
    \includegraphics[width=\textwidth]{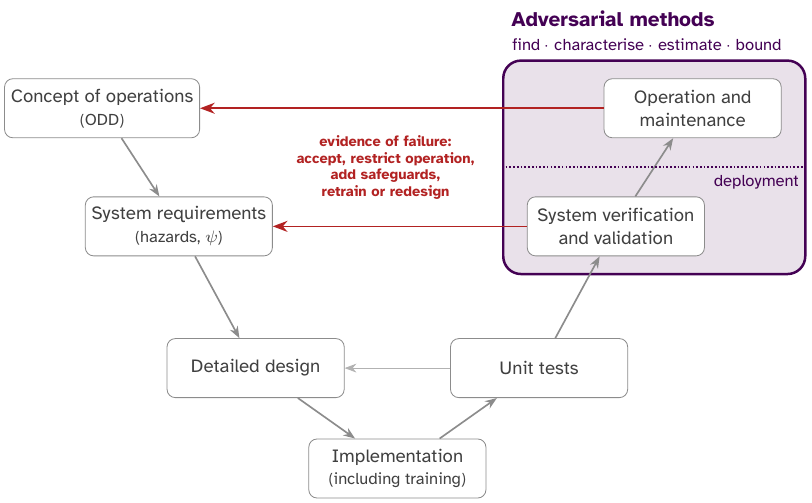}
    \caption{The place for adversarial methods in the application of the V model of systems engineering to complex models}
    \label{fig:vmodel}
\end{figure}

Engineering disciplines responsible for safety-critical systems learned, often through failure, that those who design a system should not be the only ones to judge whether it is safe. Systems engineering organises this verification within the V model (Figure~\ref{fig:vmodel}), where requirements and design are defined on its left arm and verified on its right, at multiple levels of integration. Adversarial methods test requirements at system level, before deployment and in operation.

\subsection{Motivation}\label{sect:intro_motivation}

Policy on AI safety has grown rapidly \cite{OfficialJournaloftheEuropeanUnion2024REGULATIONAct, Tabassi2023Artificial1.0, BSI2023BSSystem}, but it differs from mature engineering standards \cite{DiFrancesco2025}, which instruct what to assess, with what information, which calculations to complete, and what result is acceptable. Similarly, functional safety standards scale the required independence of assessment with the level of risk \cite{BritishStandardsInstitution2018BSSafety}, and airborne software must meet verification objectives with independence at the highest design assurance levels.  
These regimes are \emph{specific}, defining what must be checked, by what methods, and against what acceptance criteria. Exceptions in AI policy are specific to a sector or application: type approval of automated driving systems in the EU sets performance requirements and tests \cite{EuropeanCommission2022CommissionVehicles}, and China's national standard for generative AI services sets a minimum pass rate (albeit a point estimate that is not hazard specific) for generated content \cite{StateAdministrationforMarketRegulation2025NationalServices}. These show that specific requirements are possible, but they do not extend to complex models in general. As safety outcomes increasingly depend on the outputs of complex, data-driven models, their \emph{model risk} should similarly be evaluated \cite{DiFrancesco2025IsModels}. Risk management requires an understanding of how reliable a model is, not just how accurate it is on average or stand-alone instances of high performance \cite{DiFrancesco2025IsModels}.

Robustness assessment of neural networks is the subject of an emerging series of international standards \cite{BritishStandardsInstitution2023BSMethods}. The EU AI Act already requires high-risk systems to be `resilient' to \emph{inputs designed to cause the AI model to make a mistake} \cite{OfficialJournaloftheEuropeanUnion2024REGULATIONAct}. The Act also acknowledges that methods for quantifying robustness (and benchmarking) are yet to be developed.

Adversarial methods can form part of this missing detail: targeting testing where failures are most likely, injecting faults where they are most informative, and finding vulnerabilities that are plausible in operation. In this paper a review of the current scientific literature on these methods is presented, in the context of assurance. 

\subsection{Contributions}\label{sect:intro_contrib}

Verification, testing, and adversarial attack and defence for deep neural networks have been surveyed with a focus on the local robustness of feedforward classifiers \cite{Huang2020AInterpretability}. These techniques are acknowledged not yet to provide clear assurance evidence for certification, and robustness is not related to the distribution of inputs in operation. Algorithms for black-box safety validation of cyber-physical systems have been organised into falsification, most-likely failure analysis and failure probability estimation \cite{Corso2021ASystems}, a framing since developed further \cite{MykelJ.Kochenderfer2026AlgorithmsValidation}. There, failure probability is compared with an acceptable threshold, but formal verification is excluded, consequence is not modelled, and the adversary represents environmental disturbance rather than an intelligent attacker. Machine learning safety techniques have been mapped to safety engineering strategies \cite{Mohseni2023TaxonomyPrimer}, without guidance on analysing the information they provide or how it supports an assurance case. Structured assurance frameworks translate system risk into performance and robustness requirements \cite{Hawkins2021GuidanceAMLAS}, and argue safety at the level of the system \cite{Hawkins2026GuidanceSACE, Habli2025TheCases}. These take risk acceptance criteria as an exogenous input, agreed with stakeholders, and establish sufficiency through structured argument and expert review; none prescribes how evidence from testing should be analysed and coherently evaluated against those criteria. The methods reviewed here are intended to inform that evaluation. Most recently, adversarial machine learning has been surveyed across the ML lifecycle and mapped to security and governance frameworks \cite{Tekeste2026AdversarialStandards}, with robustness restricted to an intelligent attacker and natural disturbances explicitly excluded.

This review builds on existing work with two contributions, both demonstrated in a worked example (Section~\ref{sect:example}):

\begin{enumerate}
  \item \emph{A single formulation.} Adversarial methods are treated as searches over disturbances, of which the classical adversarial example is a special case (Section~\ref{sect:framing}). Algorithm classes are distinguished by what each requires of the system (Section~\ref{sect:frame_models}, Table~\ref{tab:requirements}), and four families of task by the information each provides about the failure domain (Section~\ref{sect:methods}), extending an existing taxonomy \cite{Corso2021ASystems, MykelJ.Kochenderfer2026AlgorithmsValidation}.
  \item \emph{A relation to assurance claims.} Risk, combining reliability and resilience, is what an assurance case must show to be tolerable, and robustness is an intermediate quantity (Section~\ref{sect:frame_failure}). The output of each family is related to the quantities it informs (Table~\ref{tab:summary}) and the claims it can support (Section~\ref{sect:impl}), which formally relates the complementary roles of robustness and explainability to risk.
\end{enumerate}

\section{Complex model representation}\label{sect:framing}

\subsection{Systems and disturbances}\label{sect:frame_systems}

Adversarial methods have developed largely independently in security, formal verification and cyber-physical systems communities. To describe them consistently, this review adopts a common formulation, based on \cite{MykelJ.Kochenderfer2026AlgorithmsValidation}, in which a system comprises:

\begin{itemize}
    \item a \textbf{sensor}, producing observations (data) $o_t$ of a true state $s_t$
    \item a \textbf{model}, which processes $o_t$ to produce an action or output $a_t$
    \item an \textbf{environment}, which may provide an updated state (for closed-loop models)
\end{itemize}

\begin{figure}[ht]
  \centering
  \includegraphics[width=\textwidth]{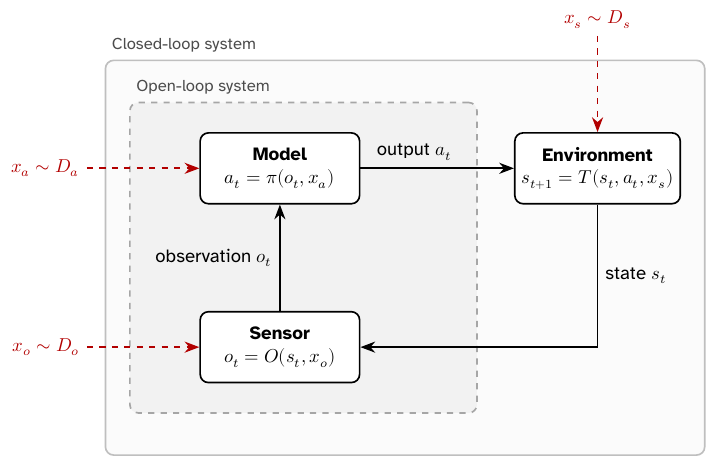}
    
  \caption{System formulation, based on \cite{MykelJ.Kochenderfer2026AlgorithmsValidation}. Adversarial methods search over disturbances $x$, instead of sampling from their distributions, $D$}
  
  \label{fig:system}
\end{figure}

Each component may include stochastic \emph{disturbances}, which can represent noise, or targeted perturbations. As shown in Figure~\ref{fig:system}, each is a function of its inputs and these disturbances, drawn from an operational distribution, $D$. Adversarial methods replace sampling from these distributions with a deliberate search. For open-loop systems (outputs do not affect future inputs) the formulation simplifies to a single step, but note that the environment can still determine the consequence of the output.

A sequence of states, data and actions forms a trajectory $\tau$, and the operational disturbance distributions induce a distribution over trajectories, $p(\tau)$. Controlling the disturbances, in place of sampling them, is what makes systematic search for failures possible.

Generative \emph{adversarial} networks (GANs) \cite{Goodfellow2014GenerativeNets} share a name with the methods reviewed here, but not a purpose. In a GAN, the adversary is a separate network to help a model imitate a data distribution. It is part of how a model is built, rather than a search for the conditions under which a deployed system fails.

\subsection{Failure and risk}\label{sect:frame_failure}
 
Searching for failures requires a precise definition of failure. A \emph{specification} $\psi$ is the set of acceptable trajectories, which can be identified from a hazard analysis. Failure is any trajectory outside it, $\tau \notin \psi$.
 
Three distinct properties can then be defined. A Boolean specification says only whether a trajectory fails, whereas \emph{robustness} (or robustness margin), $\rho_{x}$, also says by how much. It is how much a system can tolerate before failing: the distance from a case $x$ to the nearest failure, taken as negative if $x$ already fails. From a reference case $\bar{x}$, it is the smallest perturbation that causes failure, see Equation~\ref{eq:robustness}. This is a familiar measure \cite{Madry2019TowardsAttacks} in machine learning. The distance can equally be measured on the trajectory $\tau(x)$ \cite{Fainekos2009RobustnessSignals}, where it can account for timing as well as magnitude \cite{AlexandreDonze2010RobustSignals}. Failure search can then be framed as optimisation: find the disturbance $x$ that minimises $\rho_{x}(x)$, which underlies several tasks in Section~\ref{sect:methods}.

\begin{equation}\label{eq:robustness}
  \rho_{x}(\bar{x}) = \min_x \lVert x - \bar{x} \rVert
  \quad \text{such that} \quad \tau(x) \notin \psi .
\end{equation}

Crucially, robustness does not quantify how probable or consequential the failing disturbance is. \textbf{Robustness is therefore an insufficient measure for assurance and can even be misleading}: a system operating consistently close to its threshold can be less likely to fail than an erratic one with a larger margin, and one such example is provided in Section~\ref{sect:example_robustness}. \emph{Reliability} is the probability of safe operation, $1 - p_{\text{fail}}$, (see Equation~\ref{eq:pfail}) under specified (operational) disturbance distributions, and can sometimes be estimated from robustness evidence \cite{Zhao2021AssessingProfiles}. \emph{Resilience} describes what happens after a failure: how long recovery takes, and the rate at which losses accrue until then. If consequences accrue at a rate $c(t)$ from the time of failure $t_f$ until recovery at $t_r$, the consequence of a failure is as defined in Equation~\ref{eq:conseq} \cite{Bruneau2003ACommunities}. Note that this may include a static loss incurred at the time of failure, as well as further losses that accrue before recovery. The risk (expected consequence) combines the results of a (loss of) resilience and reliability analysis, as shown in Equation~\ref{eq:risk}. 

\begin{equation}
  p_{\text{fail}}
  = \mathop{\mathbb{E}}_{\tau \sim p(\tau)}\big[\mathbb{I}\{\tau \notin \psi\}\big]
  \label{eq:pfail}
\end{equation}

\begin{equation}\label{eq:conseq}
    C = \int_{t_f}^{t_r} c(t)\, \mathrm{d}t
\end{equation}

\begin{equation}\label{eq:risk}
  R = p_{\text{fail}} \times \mathbb{E}\big[C \mid \tau \notin \psi\big]
\end{equation}

\begin{figure}
    \centering
    \includegraphics[width=\textwidth]{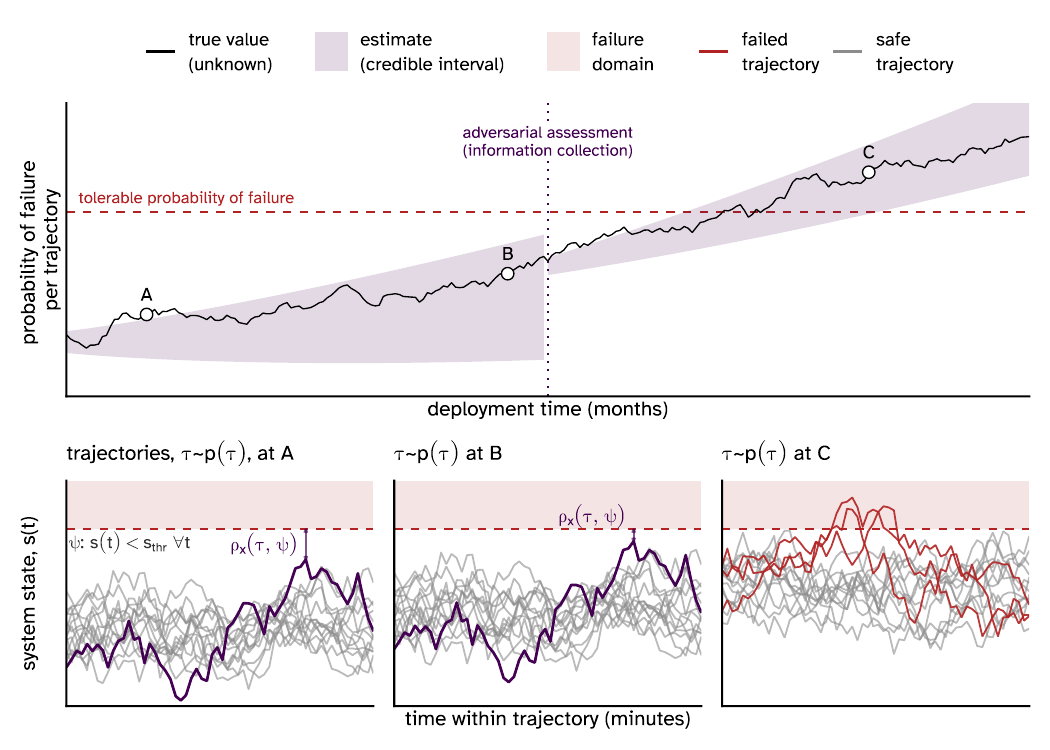}
    \caption{Adversarial methods as information collection for risk quantification}
    \label{fig:trajectories}
\end{figure}

Figure~\ref{fig:trajectories} illustrates these concepts. The lower panels show trajectories sampled from operation, at three points. The specification $\psi$ requires the system state to remain below a threshold and trajectories that enter the shaded failure domain violate it. The robustness $\rho_{x}$ of the trajectory closest to failure is the gap between its peak and the threshold. As the operational distribution drifts over time, it shrinks. The upper panel shows the corresponding probability of failure, $p_{\text{fail}}$ (Equation~\ref{eq:pfail}), and the uncertainty in its estimate, which grows between assessments.

\subsection{Risk-based assurance}\label{sect:frame_assurance}

An assurance case is a structured argument, supported by evidence, that a system is acceptably safe for a given application \citep{Hawkins2021GuidanceAMLAS}. In risk-based assurance, its top-level claim is that the risk $R$ (Equation~\ref{eq:risk}) is tolerable. What is tolerable is not a technical question alone, and is agreed with those who bear the risk \citep{Habli2025TheCases}; adversarial methods inform that decision and do not make it.

Tolerability is judged against criteria. In the framework used by the UK Health and Safety Executive \citep{HealthandSafetyExecutiveHSE2001}, a risk is unacceptable above an upper level, broadly acceptable below a lower level, and tolerable between them only if it has been reduced as low as reasonably practicable (ALARP), that is, until the cost of further reduction would be grossly disproportionate to the benefit. Where a single failure can harm many people, criteria are also placed on the frequency $F$ of events that cause $N$ or more fatalities, known as F--N curves \cite{Vanem2012}, which may depend on the distribution of the consequence $C$ and not only its mean.

Evidence for the claim is information, and it is imperfect. In the assurance of physical assets, an inspection is characterised by its probability of detection \citep{DiFrancesco}, its findings update an estimate of reliability \citep{Straub2016}, and inspections are prioritised by risk \citep{BritishStandardsInstitution2018BSFramework}. Figure~\ref{fig:trajectories} shows the same cycle for a complex model: the probability of failure is uncertain, the uncertainty grows as the operational distribution drifts, and an assessment reduces it. Section~\ref{sect:methods} reviews the methods that provide this information, and Section~\ref{sect:impl} discusses what it means for the claim.

\subsection{Model characteristics}\label{sect:frame_models}
 
The methods reviewed in Section~\ref{sect:methods} are largely independent of model type: the same method can be applied to an image classifier, a clinical risk score or a reinforcement learning policy. What determines which methods are applicable is a small number of characteristics of the deployed system, rather than of the model alone. Four are considered here, each corresponding to a component of Figure~\ref{fig:system}: what an assessor can see inside the model, the nature of the disturbances, whether the environment closes the loop, and whether the model itself is a source of randomness.
 
\paragraph{Model access}
Methods differ in what information they require of the model. The minimum is \emph{query access}, or \emph{black-box} access: the ability to evaluate the system for a chosen disturbance, $x \mapsto \rho_{x}(x)$, without seeing inside it. \emph{White-box} access additionally exposes the model's internal structure, such as its architecture and weights. If the model and the rest of the system are differentiable, this also gives gradients, $\nabla_x \rho_{x}$, which point towards failure and allow efficient search in high dimensions.\footnote{Gradients can also be approximated from queries alone, at the cost of many more evaluations.} Intermediate, \emph{grey-box} access, such as output probabilities without weights, is typical of commercial models, including large language models.
 
\paragraph{Input space}
Gradient-based search requires a continuous (differentiable) input space, such as image pixels, audio for speech recognition, or the physical parameters of a simulation. Discrete inputs, such as prompts to a language model or categorical features in a tabular risk score, instead require discrete search, or algorithm classes that do not rely on gradients, such as red teaming. The dimension of the input space also matters: a learned surrogate with tens of physical parameters admits dense sampling, sensitivity analysis and formal verification, whereas an image with millions of pixels generally does not.

\paragraph{Feedback loops}
For open-loop systems, such as a classifier or a risk score, a failure is caused by a single disturbance $x$. For closed-loop systems, such as a controller or an agentic language model, failures emerge from a sequence of disturbances, $x = (x_1, \dots, x_H)$. The search space then grows with the time horizon $H$, and evaluating each candidate requires a simulator of the environment.
 
\paragraph{Output stochasticity}
If the model's output depends on an internal disturbance $x_a$, as for a stochastic policy or a language model sampled at non-zero temperature, then a fixed observation disturbance $x_o$ alone no longer determines whether a failure occurs. The relevant quantity becomes a conditional failure probability, shown in Equation~\ref{eq:stochastic}. Assessing a single test case then becomes an estimation problem requiring sampling.

\begin{equation}
    p_{\text{fail}}(x_o) = \mathop{\mathbb{E}}_{x_a \sim D_a}
    \big[\mathbb{I}\{\tau(x_o, x_a) \notin \psi\}\big]
    \label{eq:stochastic}
\end{equation}
 
Together, these characteristics determine which classes of algorithm can be used, as summarised in Table~\ref{tab:requirements}. The families in the final column are detailed in Section~\ref{sect:methods}. Algorithm classes that need only query access, such as sampling and derivative-free optimisation, apply to almost any system, including those an independent assessor cannot inspect, but their cost grows with the dimension of the search space and the rarity of failure. Those that exploit gradients or internal structure are more efficient, but apply to a narrower range of systems.

\begin{table}[ht]
  \centering
  \small
  \renewcommand{\arraystretch}{1.25}
  \setlength{\tabcolsep}{4pt}
  \begin{tabularx}{\textwidth}{@{}>{\raggedright}p{1.75cm}>{\raggedright}X>{\raggedright}p{1.4cm}>{\raggedright}p{1.6cm}>{\raggedright}p{1.0cm}>{\raggedright}p{2.0cm}>{\raggedright\arraybackslash}p{2.1cm}@{}}
    \toprule
    Algorithm class & What it does & Access & Input space & Loop & Output & Families served \\
    \midrule
    Gradient-based search &
      Follows the gradient $\nabla_x \rho_{x}$ towards failure
      \cite{Madry2019TowardsAttacks} &
      Gradients & Continuous & Open &
      Deterministic, or averaged over $x_a$ \cite{Athalye2018SynthesizingExamples} &
      Finding, Characterising \\
    Derivative-free optimisation &
      Proposes disturbances using only evaluations of $\rho_{x}$, for
      example by Bayesian optimisation \cite{Rios2013Derivative-freeImplementations} &
      Query & Any & Any & Any &
      Finding, Characterising \\
    Sequential search &
      Plans or learns a sequence of disturbances that drives a simulation
      to failure \cite{Corso2021ASystems} &
      Query, plus simulator & Any & Closed & Any &
      Finding \\
    Red teaming &
      People, or other models, write test inputs intended to cause
      failure \cite{Perez2022RedModels} &
      Query & Discrete (e.g.\ language) & Any & Any &
      Finding \\
    Sampling &
      Draws disturbances from $D$, or from a distribution concentrated
      near failure and reweights
      \cite{MykelJ.Kochenderfer2026AlgorithmsValidation} &
      Query, plus $D$ & Any & Any & Any &
      Characterising, Estimating \\
    Sensitivity analysis &
      Apportions variation in failure among the components of the
      disturbance \cite{Iooss2015AMethods} &
      Query, plus $D$ & Low to moderate dimension & Any & Any &
      Characterising \\
    Formal verification &
      Proves that no failure exists within a set of disturbances, exactly
      or with conservative bounds \cite{Liu2020AlgorithmsNetworks} &
      Internal structure & Continuous, small to moderate models & Any &
      Deterministic &
      Finding, Bounding \\
    Randomised smoothing &
      Certifies a noise-averaged version of the model
      \cite{Cohen2019CertifiedSmoothing} &
      Query & Continuous & Open & Deterministic &
      Bounding \\
    \bottomrule
  \end{tabularx}
  \caption{Requirements of key algorithm classes, against the four characteristics of Section~\ref{sect:frame_models}}
  \label{tab:requirements}
\end{table}

\section{Adversarial Methods}\label{sect:methods}
 
\subsection{Introduction}\label{sect:methods_intro}
 
Adversarial methods are grouped here into four families of task, by the question each answers: finding failures, characterising them, estimating their probability, and bounding behaviour. Each family asks a different question of the same object, the failure domain $\mathcal{F}$: the set of disturbances that lead to failure, as defined in Equation~\ref{eq:fail_domain}.

\begin{equation}
  \mathcal{F} = \{x : \tau(x) \notin \psi\}
  \label{eq:fail_domain}
\end{equation}

\begin{figure}
    \centering
    \includegraphics[width=\textwidth]{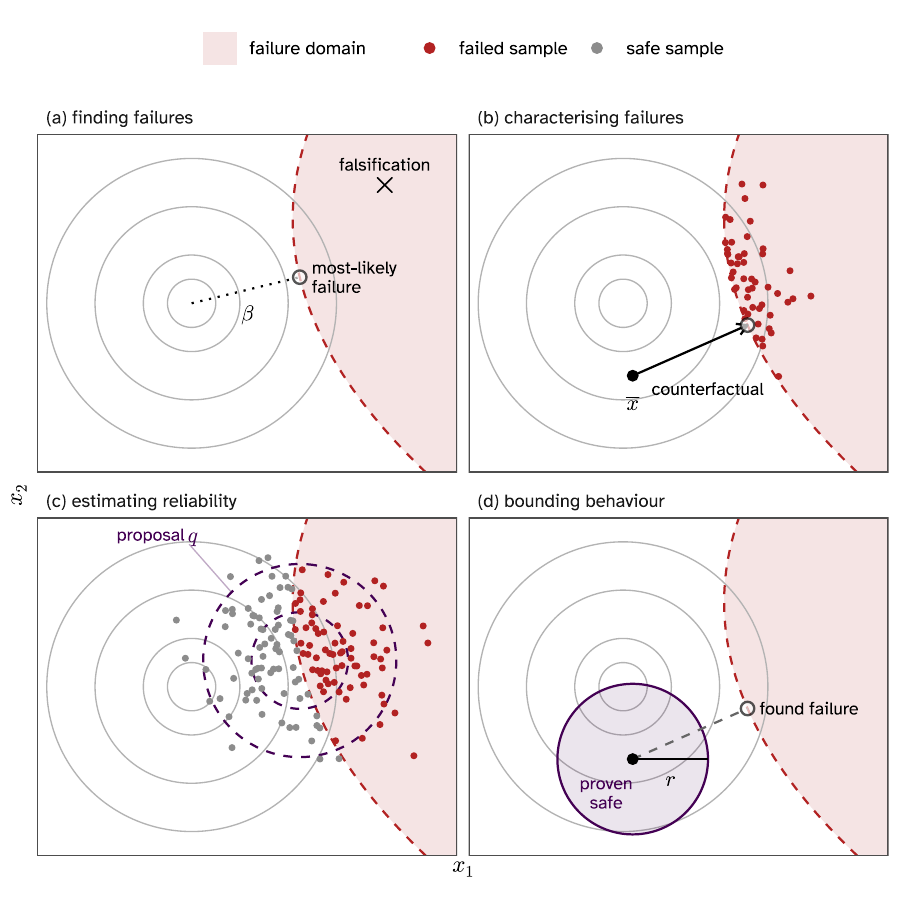}
    \caption{The four families of task, applied in a two-dimensional disturbance space}
    \label{fig:families}
\end{figure}

The families target different features of $\mathcal{F}$: a single point in it, whether any point, the most probable, or the nearest to a reference case (finding); its geometry relative to a reference case, its distribution, or the disturbances that drive it (characterising); its total probability (estimating); or its absence from a specified set (bounding). This is shown graphically in Figure~\ref{fig:families}. The question each family answers is summarised in Table~\ref{tab:families}, and the components of risk each task informs are in Table~\ref{tab:summary}.

The families are not mutually exclusive. The same algorithm class (Table~\ref{tab:requirements}) can serve several families, and which can be used depends on the characteristics of Section~\ref{sect:frame_models}. A task can also serve two families, as counterfactual analysis does (Section~\ref{sect:adv_failures}), and the output of one task often feeds another, as when a most-likely failure centres the proposal for estimation. Nor are the families intended to exhaust the evidence an assurance case may use. For instance, disturbances that act through training, such as data poisoning, are not reviewed here.

\subsection{Finding failures}\label{sect:adv_find}

\emph{Falsification} asks whether the system can fail, by searching for any $x \in \mathcal{F}$. It is usually posed as minimising robustness over an admissible set $\mathcal{X}$, stopping once $\rho_{x} < 0$, as shown in Equation~\ref{eq:falsification}. It is a stress test, with no regard for how likely the failing disturbance is. The classical adversarial example is a perturbation of an input, too small to be noticed by humans, which changes the output of a classifier \cite{Szegedy2014IntriguingNetworks, Goodfellow2015ExplainingExamples}. It is falsification over a norm ball of sensor disturbances, solved by gradient-based search \cite{Madry2019TowardsAttacks}. Derivative-free optimisation needs only query access, so it can treat the system as a black box \cite{Rios2013Derivative-freeImplementations}. Planning and reinforcement learning search over sequences of disturbances, for closed-loop systems \cite{Corso2021ASystems}, and red teaming searches over prompts for language models \cite{Perez2022RedModels}. The output is a failure, or none. The information content (and subsequent value) of this evidence depends on the quality of the search.

\begin{equation}
    x^{\star} \in \arg\min_{x \in \mathcal{X}} \rho_{x}(x)
    \label{eq:falsification}
\end{equation}
 
Falsification may return failures that are implausible in operation, whereas \emph{most-likely failure} analysis seeks the failure of highest probability under the operational distribution, as shown in Equation~\ref{eq:mlf}.

\begin{equation}        
    x^\star \in \arg\max_{x \in \mathcal{F}} p(x)
    \label{eq:mlf}
\end{equation}

Adaptive stress testing solves this for sequential systems with reinforcement learning, rewarding the log-likelihood of each disturbance \cite{Lee2020AdaptiveLearning}. The same objective underlies the first-order reliability method \cite{Melchers2018} where disturbances are transformed to independent standard normal variables $u$, and the most likely failure is the point of $\mathcal{F}$ closest to the origin. Most-likely failure analysis therefore also gives a first-order estimate of reliability.
 
A \emph{counterfactual analysis} asks how close a specific case is to failing. From a reference case $\bar{x}$, typically one that does not fail, it seeks the nearest failure under a distance $d$, as shown in Equation~\ref{eq:counterfactual}. Where $d$ is a norm, this is the robustness problem of Equation~\ref{eq:robustness}.

\begin{equation}
    x^\star \in \arg\min_{x \in \mathcal{F}} d(x, \bar{x})
    \label{eq:counterfactual}
\end{equation}

An attack that minimises the size of a perturbation subject to classification as a chosen target class \cite{Carlini2017TowardsNetworks} is a counterfactual in this sense. Since the minimum is not guaranteed, the result is an upper bound on robustness, which can refute but not establish a robustness claim. Counterfactual explanations instead take $\mathcal{F}$ to be the set of inputs receiving a specified alternative output \cite{SandraWachter2018CounterfactualGDPR}. The meaning of a counterfactual depends on which disturbance is searched. Over $x_o$, it asks what measurement error would cause failure, as implemented in \cite{DiFrancesco2025IsModels}. Alternatively, scaling $d$ by the variability of $D$, such as a distance weighted by each feature's dispersion \cite{SandraWachter2018CounterfactualGDPR} or a Mahalanobis distance, favours plausible counterfactuals.

In standard normal space, the most-likely failure is the failure nearest the origin: a counterfactual with the origin as its reference case. As searches, falsification, most-likely failure analysis and counterfactual analysis are therefore one problem with three objectives: any failure, the most probable, and the nearest to a reference case.
 
\subsection{Characterising failures}\label{sect:adv_failures}

Finding (Section~\ref{sect:adv_find}) returns a single failure, whereas characterising describes the failure domain more broadly, i.e. how failures are distributed within it, and which disturbances drive them. Characterisations of $\mathcal{F}$ may be built from many failure identifications.

Counterfactual analysis (Equation~\ref{eq:counterfactual}) belongs to both families. It is solved as a search for a single failure, but the question it answers is how a specific case would fail. The distance and direction from $\bar{x}$ to the nearest failure describe the local geometry of $\mathcal{F}$, and counterfactuals from many reference cases locate its boundary.

A single failure does not describe how a system fails. \emph{Failure-distribution analysis} samples from the distribution of disturbances conditional on failure, see Equation~\ref{eq:fail_dist}.

\begin{equation}
  p(x \mid x \in \mathcal{F})
  = \frac{\mathbb{I}\{x \in \mathcal{F}\}\, p(x)}{p_{\text{fail}}}
  \label{eq:fail_dist}
\end{equation}

Markov chain and sequential Monte Carlo methods sample from $p(x \mid x \in \mathcal{F})$, typically smoothing the indicator using robustness so the sampler can move towards failure \cite{MykelJ.Kochenderfer2026AlgorithmsValidation}. Clustering the samples identifies distinct failure modes. If trajectories are simulated beyond the point of failure, the samples may also inform the distribution of consequences and recovery times, which is evidence of resilience.
 
\emph{Failure attribution} asks which disturbances drive failure. Variance-based sensitivity analysis is designed to attribute the variance of a quantity of interest $Y$ among the disturbance components. The first-order Sobol index of $x_i$ is defined in Equation~\ref{eq:sobol}, \cite{Sobol2001GlobalEstimates}.

\begin{equation}
    S_i = \frac{\operatorname{Var}\big(\mathbb{E}[Y \mid x_i]\big)}
    {\operatorname{Var}(Y)}
    \label{eq:sobol}
\end{equation}

Attribution methods in explainable machine learning take $Y$ to be the model output. For assurance, taking $Y$ to be the failure indicator, the robustness $\rho_{x}$ or the consequence $C$ instead identifies the disturbances that most affect reliability or resilience, and so where risk controls would be most effective.

\subsection{Estimating reliability}\label{sect:adv_reliability}

The target of reliability estimation is the probability mass in the failure domain (Equation~\ref{eq:pfail}). Direct Monte Carlo estimates this as the fraction of $N_{\text{MC}}$ disturbances, sampled i.i.d. from $D$, that fail, but it is inefficient for rare failures \cite{Straub2016}. If none of these samples fails, they support only $p_{\text{fail}} \lesssim 3/N_{\text{MC}}$ with 95\% confidence \cite{Hanley1983IfRight}.

Variance-reduction algorithms concentrate effort near the failure domain. Since trajectories are determined by disturbances, importance sampling \cite{Tokdar2010} draws disturbances from a more informative proposal $q$ and re-weights by their likelihood ratio, as shown in Equation~\ref{eq:is}.

\begin{equation}
    \hat{p}_{\text{fail}} = \frac{1}{N_{\text{IS}}} \sum_{i=1}^{N_{\text{IS}}}
    \mathbb{I}\{\tau(x_i) \notin \psi\}\, \frac{p(x_i)}{q(x_i)},
    \qquad x_i \sim q
    \label{eq:is}
\end{equation}

Most-likely failures can centre $q$, and adaptive schemes such as the cross-entropy method refine it; the latter has been applied to testing of autonomous vehicles \cite{OKelly2018ScalableSimulation}. Subset simulation \cite{Au2001a} and multilevel splitting \cite{Webb2019ARobustness} instead write a small probability as a product of larger conditional probabilities, over decreasing robustness thresholds $\rho_1 > \dots > \rho_K = 0$, each of which can be estimated from far fewer samples.

If trajectories are simulated until recovery, replacing the indicator with the consequence $C(\tau)$, which is zero for trajectories that do not fail, gives a direct estimate of risk (Equation~\ref{eq:risk}). Direct Monte Carlo and importance sampling apply unchanged, though a proposal tuned to failure probability may under-sample rare, high-consequence failures. During monitoring of deployed systems these rare-event probabilities can be updated \cite{Straub2016}, supporting ongoing comparison with a risk tolerance.

\subsection{Bounding behaviour}\label{sect:adv_bounding}

\emph{Formal verification} seeks to prove that the failure domain does not intersect a specified set of disturbances. Complete verifiers encode a model exactly, for example as a satisfiability \cite{Katz2017Reluplex:Networks} or mixed-integer problem \cite{Tjeng2017EvaluatingProgramming}, and always reach a definite answer, but scale poorly. Incomplete verifiers propagate bounds through a model and proofs become more challenging. Reachability analysis extends this to closed loop, over-approximating the states reachable over time \cite{MykelJ.Kochenderfer2026AlgorithmsValidation} and proofs hold only within $\mathcal{X}$. Where the probability of operating outside $\mathcal{X}$ can be estimated, it bounds reliability, $p_{\text{fail}} \le \Pr(x \notin \mathcal{X})$, and a return to the safe set within a bounded time can again support quantification of resilience.
 
\emph{Certified robustness} guarantees that an output cannot change within a radius of a given input. As shown in Equation~\ref{eq:smoothing}, randomised smoothing \cite{Cohen2019CertifiedSmoothing} replaces the model with the class it most often predicts under Gaussian noise of scale $\sigma$, and certifies that this smoothed classifier is constant within an $\ell_2$ radius. The probabilities of the two most likely classes are $p_{A}$ and $p_{B}$. Note that the guarantee applies to the smoothed classifier, not the original model, and holds with a stated statistical confidence.

\begin{equation}
  r = \frac{\sigma}{2}\big(\Phi^{-1}(p_A) - \Phi^{-1}(p_B)\big)
  \label{eq:smoothing}
\end{equation}

Bounding and finding tasks meet at the robustness, $\rho_{x}$. A certified radius is a lower bound on $\rho_{x}$ at $\bar{x}$; any failure found at distance $d$, e.g. by falsification or counterfactual analysis, is an upper bound.

\subsection{Summary}\label{sect:adv_summary}

Each family answers a different question about the same failure domain, as summarised in Table~\ref{tab:families}. The output of each task and the components of risk it informs are presented in Table~\ref{tab:summary}.

\begin{table}[ht]
  \centering
  \small
  \renewcommand{\arraystretch}{1.25}
  \setlength{\tabcolsep}{4pt}
  \begin{tabularx}{\textwidth}{@{}>{\raggedright}p{2.3cm}>{\raggedright}X>{\raggedright\arraybackslash}p{6.2cm}@{}}
    \toprule
    Family & Question & Formally \\
    \midrule
    Finding &
      Can it be made to fail? &
      $\exists\, x \in \mathcal{X} : \tau(x) \notin \psi$,
      i.e.\ $\mathcal{F} \cap \mathcal{X} \neq \emptyset$ \\
    Characterising &
      When it fails, how, where and why? &
        geometry: $\argmin\limits_{x \in \mathcal{F}} d(x, \bar{x})$; \newline \newline
        distribution: $p(x \mid x \in \mathcal{F})$; \newline
        drivers: $S_i$ (Equation~\ref{eq:sobol}) \\
    Estimating &
      How plausible is failure in use? &
        $\E\limits_{x \sim D}\big[\mathbb{I}\{x \in \mathcal{F}\}\big]$ \\
    Bounding &
      Can we prove it will not fail? &
      $\forall\, x \in \mathcal{X} : \tau(x) \in \psi$,
      i.e.\ $\mathcal{F} \cap \mathcal{X} = \emptyset$ \\
    \bottomrule
  \end{tabularx}
  \caption{Information provided by each of the four families of task regarding failure}
  \label{tab:families}
\end{table}
 
\begin{landscape}
\begin{table}[p]
  \centering
  \small
  \renewcommand{\tabularxcolumn}[1]{>{\raggedright\arraybackslash}p{#1}}
  \begin{tabularx}{\linewidth}{@{}llXXXXl@{}}
    \toprule
    & & & \multicolumn{2}{c}{Components of risk} & & \\
    \cmidrule(lr){4-5}
    Family & Task & Robustness, $\rho_x$ & Reliability & Resilience &
      Contribution to assurance & References \\
    \midrule
    Finding & Falsification &
      upper bound, if searching around $\bar{x}$ &
      if the search can be represented as a likelihood (Section~\ref{sect:example_power}) &
      if simulated past failure &
      evidence that failures exist &
      \cite{Madry2019TowardsAttacks, Corso2021ASystems} \\
    & Most-likely failure &
      in standard normal space &
      \cmark, first-order estimate &
      if simulated past failure &
      prioritising failures \newline centres the proposal $q$ &
      \cite{Lee2020AdaptiveLearning, Melchers2018} \\
    \midrule
    \begin{tabular}[t]{@{}l@{}}Finding,\\characterising\end{tabular} & Counterfactual &
      upper bound on $\rho_x(\bar{x})$ &
      with a perturbation model, aggregated over $D$ &
      \XSolidBrush &
      explaining failures &
      \cite{SandraWachter2018CounterfactualGDPR, Carlini2017TowardsNetworks} \\
    \midrule
    Characterising & Failure distribution &
      \XSolidBrush &
      Some samplers also estimate $p_{\text{fail}}$ &
      if simulated past failure &
      failure modes \newline proposal for importance sampling &
      \cite{MykelJ.Kochenderfer2026AlgorithmsValidation} \\
    & Failure attribution &
      \XSolidBrush &
      drivers of $p_{\text{fail}}$, not its value &
      drivers of $C$, if applied conditional on failure &
      where to search and target risk mitigation &
      \cite{Sobol2001GlobalEstimates} \\
    \midrule
    Estimating & Failure probability &
      \XSolidBrush &
      \cmark, with uncertainty &
      $R$, if simulated to recovery &
      evaluation against a reliability or risk tolerance &
      \cite{OKelly2018ScalableSimulation, Au2001a, Melchers2018} \\
    \midrule
    Bounding & Formal verification &
      lower bound, if $\mathcal{X}$ contains all inputs within a distance $\varepsilon$ of $\bar{x}$ &
      $p_{\text{fail}} \le \Pr(x \notin \mathcal{X})$ &
      bounded recovery time &
      guarantees (proof of no failure) within $\mathcal{X}$, including against an attacker &
      \cite{Katz2017Reluplex:Networks, Liu2020AlgorithmsNetworks} \\
    & Certified robustness &
      lower bound on $\rho_x(\bar{x})$, for the smoothed model &
      with a perturbation model, aggregated over $D$ &
      \XSolidBrush &
      local guarantees &
      \cite{Cohen2019CertifiedSmoothing} \\
    \bottomrule
  \end{tabularx}
  \caption{Information each task provides about the components of risk (and robustness)}
  \label{tab:summary}
\end{table}
\end{landscape}

\section{Implications for assurance}\label{sect:impl}

\subsection{The role of adversarial methods in an assurance case}\label{sect:impl_adv}

Robustness does not appear in Equation~\ref{eq:risk}, and is relevant to assurance only insofar as it informs reliability. Robustness evidence supports a claim about risk only in combination with $D$ \cite{Zhao2021AssessingProfiles}. The exceptions to this are: prescriptive requirements for robustness (such as for high-risk systems in the current EU AI Act \cite{OfficialJournaloftheEuropeanUnion2024REGULATIONAct}) or when no credible $D$ can be assigned, for instance under an intelligent attack where disturbances are deliberately chosen.

The families of tasks outlined in Section~\ref{sect:methods} contribute different evidence (Table~\ref{tab:summary}), and a case will typically combine them. A search finds failures, characterisation describes how they might arise in operation, estimation evaluates (reliability or risk) against a tolerance, and bounding provides guarantees, where they are required and available. This evidence is conditional on $\psi$ and $D$, which must themselves be justified, and as $D$ drifts in operation, the evidence must be renewed. Testing effort is therefore best directed to where it most improves the risk decision \citep{DiFrancesco2025IsModels}.

Evidence from any adversarial method is also limited by the capability of the method that produced it, as the value of an inspection is limited by the performance of its sensing technology \citep{DiFrancesco}. For finding, the limit is the probability that a failure is found if one exists (the power of the search); for characterising, whether the samples cover every failure mode; for estimating, the bias and variance of the estimate; and for bounding, the tightness of the bound. These should be reported with the result, as the probability of detection and sizing accuracy are for an inspection.

The first of these can be made precise. Let $\pi(p)$ be the probability that a search finds a failure when the failure domain has probability $p$ under the operational distribution. An assessor's uncertainty in $p_{\text{fail}}$, with prior density $f$, is updated by either result, as shown in Equation~\ref{eq:search_power}.

\begin{equation}
    f(p \mid \text{result}) \propto f(p) \times
    \begin{cases}
        \pi(p) & \text{if a failure is found} \\
        1 - \pi(p) & \text{if not}
    \end{cases}
    \label{eq:search_power}
\end{equation}

This is how the result of an inspection updates the distribution of flaw size, with $\pi$ as the probability of detection. For direct Monte Carlo, $\pi(p) = 1 - (1 - p)^{N_{\text{MC}}}$: a failure found suggests that $p$ is not small, and none found gives the bound of Section~\ref{sect:adv_reliability}. A gradient-based search can find failures of negligible probability. If its $\pi(p)$ is high for any $p > 0$, a failure found says little about reliability, and none found is strong evidence. This has been argued in the context of testing (debugging) software \cite{Frankl1998Evaluatingsoftware}. A complete verifier has $\pi = 1$ within $\mathcal{X}$, and none found excludes failure there. One conclusion does not depend on power: a failure confirmed on the system shows that failure is possible, however it was found.

For an optimisation or a red team, $\pi$ is not known. It also depends on more than $p$, such as the shape and location of the failure domain, as the probability of detection depends on more than flaw size. As for an inspection technique, it can be measured in trials on systems with known failures \citep{HealthSafetyExecutive2006}. Section~\ref{sect:example_power} applies Equation~\ref{eq:search_power} to a search of known power.

\subsection{A note on explainability}\label{sect:impl_xai}

Policy frequently lists explainability (and interpretability) alongside assurance and safety as characteristics of trustworthy AI \citep{OfficialJournaloftheEuropeanUnion2024REGULATIONAct, Tabassi2023Artificial1.0}. Explanations serve several purposes, including accountability and the ability to contest a decision \citep{SandraWachter2018CounterfactualGDPR}, but in risk-based assurance, which asks whether $R$ is tolerable, they are not ends in themselves. \textbf{Any value of explainability to such cases comes from what it contributes to this risk management}.

Assurance is an activity with a finite budget and imperfect information, and the methods of Section~\ref{sect:methods} are most efficient when they search where failures are likely. Several explainability methods identify the disturbances that drive failure, and so inform where search effort should be placed. Additionally, explanations shown to a user can inform risk mitigation strategy, helping humans to detect erroneous outputs. Their effect is then on the reliability of the human--model system and must itself be assessed, as detailed in \cite{DiFrancesco2026AAssurance}.

Explainability and testing act on different kinds of uncertainty. Whether uncertainty is aleatory or epistemic is not a property of the system, but of the model used to describe it: variability that appears irreducible can become reducible once the variables that explain it are identified \citep{Kiureghian2009}. Explanation improves the assessor's model of how the system fails, and therefore the tests can be designed around the variables that drive failure. Uncertainty that previously appeared irreducible can then be reduced.

Consider the failure indicator $Y$, equal to one if a trajectory fails. In the extreme, without any explanation, an assessor can describe failure only by a single probability, $p_{\text{fail}}$. Testing reduces uncertainty in that one value, and why one trajectory fails when another does not is attributed to chance. Suppose an explanation identifies a variable $z$ on which failure depends, as in Section~\ref{sect:example_robustness}. The assessor's model is now a function, $p_{\text{fail}}(z; \theta)$, with uncertain parameters $\theta$, and the variability of $Y$ separates into three components, as shown in Equation~\ref{eq:total_var}.

\begin{equation}
    \operatorname{Var}(Y)
    = \underbrace{\mathbb{E}_{z,\theta}\big[\operatorname{Var}(Y \mid z, \theta)\big]}
    _{\substack{\text{(i) aleatory:}\\ \text{irreducible for a given } z}}
    + \underbrace{\mathbb{E}_z\big[\operatorname{Var}_\theta\big(p_{\text{fail}}(z; \theta)\big)\big]}
    _{\substack{\text{(ii) epistemic:}\\ \text{reduced by testing}}}
    + \underbrace{\operatorname{Var}_z\big(\mathbb{E}_\theta\big[p_{\text{fail}}(z; \theta)\big]\big)}
    _{\substack{\text{(iii) explained:}\\ \text{identified by explainability}}}
  \label{eq:total_var}
\end{equation}

\begin{itemize}
  \item[(i)] \emph{Aleatory}: the variability that remains when both $z$ and $\theta$ are known. Testing cannot reduce it; only a further explanation can.
  \item[(ii)] \emph{Epistemic}: the assessor's uncertainty in how failure depends on $z$. It results from limited evidence, and is reduced by testing.
  \item[(iii)] \emph{Explained}: the variability accounted for by $z$, that is, how far the assessor's estimate of the probability of failure differs across the values of $z$ that occur in operation.
\end{itemize}

\subsection{Parallels with hardware assurance}\label{sect:impl_hardware}

The assurance of physical assets offers a mature template (shaped by failure, \cite{Woods1996, LordCullen1990TheDisaster}) resulting in independent, risk-proportionate \cite{HealthandSafetyExecutiveHSE2001} verification. There are equivalent counterparts for much of Section~\ref{sect:methods}, as presented in Table~\ref{tab:parallels}. 
 
\begin{table}[ht]
  \centering
  \small
  \renewcommand{\arraystretch}{1.25}
  \setlength{\tabcolsep}{4pt}
  \begin{tabularx}{\textwidth}{@{}>{\raggedright}p{2.4cm}>{\raggedright}X>{\raggedright\arraybackslash}X@{}}
    \toprule
    Consideration & Physical asset & Complex model \\
    \midrule
    Pre-deployment testing &
      Material testing, proof testing &
      Finding failures, e.g.\ by falsification or fault injection (Section~\ref{sect:adv_find}) \\
    Degradation &
      Corrosion, fatigue, erosion &
      Drift in $D$; step changes from model updates \\
    Failure &
      A limit state, such as a critical flaw size &
      Violation of the specification $\psi$ \\
    Information &
      Inspection, testing and monitoring &
      Adversarial methods and operational monitoring \\
    Quality of information &
      Probability of detection, sizing accuracy &
      Power of the search; coverage of failure modes; bias and variance of $\hat{p}_{\text{fail}}$; tightness of bounds \\
    Intervention &
      reduce $p_{\text{fail}}$: repair, restrict operation \newline
      reduce $C$: leak before break design, isolation, emergency response &
      reduce $p_{\text{fail}}$: retrain or redesign, restrict operation \newline
      reduce $C$: safeguards such as fallbacks, and independent review  \\
    \bottomrule
  \end{tabularx}
  \caption{Common features between the assurance of physical assets and complex models}
  \label{tab:parallels}
\end{table}
 
The analogy has limits. A model update can immediately redefine $\mathcal{F}$, invalidating previous evidence. Every copy of a model fails on the same inputs, so failures are correlated across deployments. Surviving a proof test shows that a system's resistance exceeds that load, whereas passing a stress test shows only that the tested inputs did not fail, unless a bounding task extends the result to a generalisation. Finally, physical assets are rarely attacked by an attacker searching for their weakest point; complex models may be, and no credible $D$ then exists.

The risk management framework for medical devices assumes that harm follows a foreseeable sequence of events, such as a component failure or a use error \cite{BritishStandardsInstitution2019BSDevices}. A complex model can fail without any such event, as in the case of the automated driving system that detected a pedestrian before impact \cite{NationalTransportationSafetyBoard2018CollisionPedestrian}. The hazardous situation was not a chain of events, but a condition (a pedestrian crossing the road away from a marked crossing) under which the system fails. Such conditions make up $\mathcal{F}$ and must be found (Section~\ref{sect:adv_find}) and evaluated (Section~\ref{sect:adv_reliability}), rather than assembled from rates of individual events.

\section{Worked example: interrogating competing models}\label{sect:example}

\subsection{Problem overview}\label{sect:example_problem}

A model screens input data, accepting or rejecting an indication based on two measured features. The specification $\psi$ is that a critical defect is rejected, so failure is a false accept and $p_{\text{fail}}$ is the probability that a critical defect is accepted. The only disturbance is sizing error in the sensor, $x_o$, with $D$ independent and normal in each feature: feature 1 is measured coarsely and feature 2 precisely. Two small neural networks are proposed, which differ in architecture and training data, detailed in Table~\ref{tab:example}. The system is open-loop and deterministic. Gradient-based search (see Section~\ref{sect:frame_models}) is used, which assumes the assessor has white-box access.

This constructed example illustrates the arguments of Sections~\ref{sect:frame_failure} and~\ref{sect:impl_adv}, using counterfactual analysis, falsification (Section~\ref{sect:adv_find}) and reliability estimation (Section~\ref{sect:adv_reliability}). The analysis code used to produce the results in this paper is openly available \cite{DiFrancesco2026AnalysisModels}.

\subsection{Robustness, reliability and explainability}\label{sect:example_robustness}

\begin{figure}[ht]
  \centering
  \includegraphics[width=\textwidth]{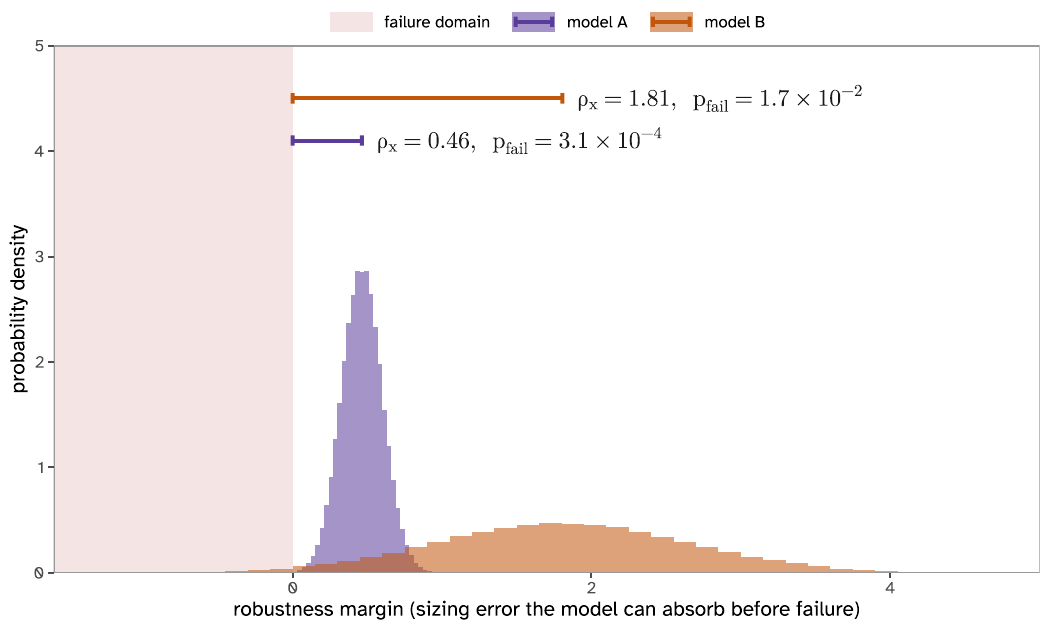}
  \caption{Robustness, $\rho_x(x)$, for $10^5$ disturbances sampled from $D$. The bar above each distribution is the robustness at the reference case}
  \label{fig:example_margins}
\end{figure}

Robustness is found by counterfactual analysis (Equation~\ref{eq:counterfactual}). A gradient search \cite{Madry2019TowardsAttacks} is run from a reference case $\bar{x}$ and a critical defect measured without error. Reliability is estimated by Monte Carlo sampling with $N_{\text{MC}} = 10^6$. Model B has a larger robustness and lower reliability than model A. For the same intended application (and consequence of failure) for both, model B is associated with higher model risk (Equation~\ref{eq:risk}) as illustrated in Figure~\ref{fig:example_margins}. 

A counterfactual analysis shows that the nearest failure of model A is displaced almost entirely in the precise feature, and that of model B mostly in the coarse feature, in which the sizing error is large. This is the variable $z$ of Section~\ref{sect:impl_xai}.

\begin{table}[ht]
  \centering
  \small
  \renewcommand{\arraystretch}{1.25}
  \begin{tabularx}{\textwidth}{@{}>{\raggedright}X>{\raggedright}p{3.6cm}>{\raggedright\arraybackslash}p{3.6cm}@{}}
    \toprule
     & Model A & Model B \\
    \midrule
    Hidden layers & $2 \times 16$, ReLU & $1 \times 32$, tanh \\
    Training data & as measured in operation & additional error of standard deviation 0.5 in each feature \\
    Robustness at the reference case, $\rho_x(\bar{x})$ & 0.46 & 1.81 \\
    $\rho_x(x)$ over $x \sim D$: mean (standard deviation) & 0.46 (0.14) & 1.80 (0.85) \\
    $p_{\text{fail}}$, direct Monte Carlo, $N_{\text{MC}} = 10^6$&
      $3.1 \times 10^{-4}$ &
      $1.7 \times 10^{-2}$ \\
    \bottomrule
  \end{tabularx}
  \caption{Robustness and reliability of two competing models}
  \label{tab:example}
\end{table}

\subsection{Quality of adversarial search}\label{sect:example_power}

Direct/crude Monte Carlo reliability estimation may be computationally expensive. Two hundred random tests of model A would be expected to contain 0.06 failures. Consider instead a search from $N_{\text{s}} = 200$ starts, disturbances sampled from $D$. From each, falsification by gradient search (Equation~\ref{eq:falsification}) looks for a failure within a reach $w$, a ball of that radius in the standard normal space of Section~\ref{sect:adv_find}, and $k$ starts reach one. The $w = 0$ case is equivalent to a random search i.e. a crude Monte Carlo estimate.

\begin{figure}[!htb]
  \centering
  \includegraphics[width=\textwidth]{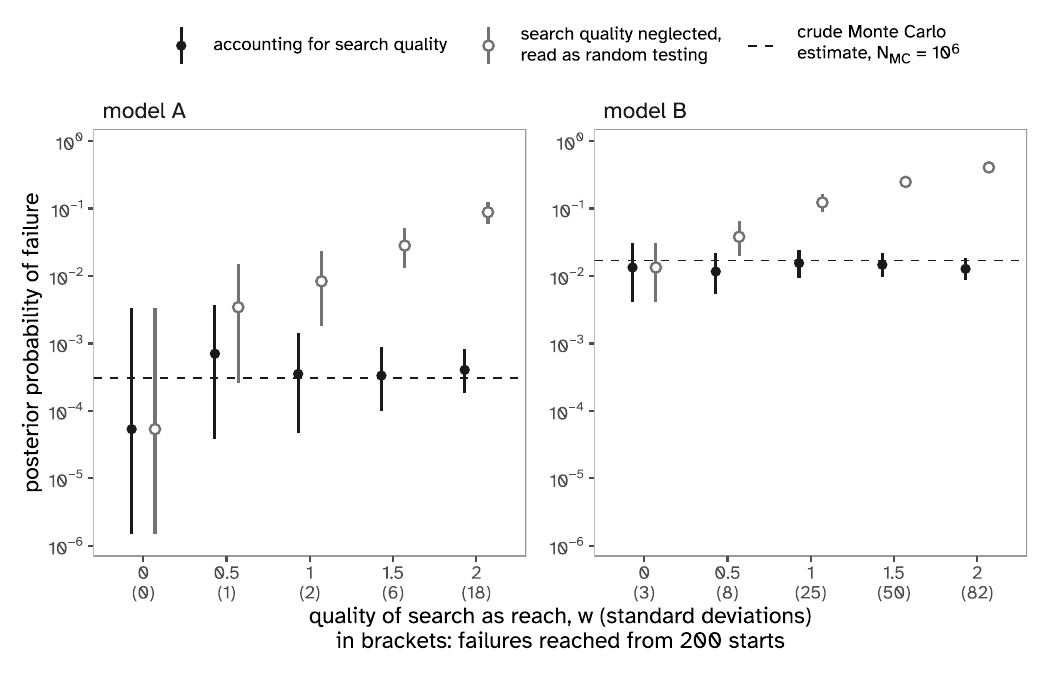}
  \caption{Posterior median and 90\% credible interval for $p_{\text{fail}}$ after a search from 200 starts, accounting for the quality (power) of the search, and neglecting it}
  \label{fig:example_power}
\end{figure}

If the boundary of $\mathcal{F}$ is flat in standard normal space, and the search reaches every failure within $w$, a start reaches a failure with the probability shown in Equation~\ref{eq:reach_detection} \cite{Ford2019AdversarialNoise}, where $\Phi$ is the standard normal distribution function. For a failure domain of the same probability and any other shape this probability is no lower \cite{Borell1975TheSpace}, so Equation~\ref{eq:reach_detection} is a lower bound on detection. It is the counterpart, for this search, of the probability of detection of an inspection (Table~\ref{tab:parallels}).

\begin{equation}
  g_w(p) = \Phi\big(\Phi^{-1}(p) + w\big)
  \label{eq:reach_detection}
\end{equation}

The quality of the search can be represented as a likelihood function, such that coherent posterior estimates of reliability can be obtained. In this case, since the starts are independent, $k$ is binomial and the updated (posterior) density of $p$ is as shown in Equation~\ref{eq:reach_posterior}. Figure~\ref{fig:example_power} shows the posterior at five values of $w$, from a prior that is uniform in $\log p$ between $10^{-6}$ and 1.

\begin{equation}
  f(p \mid k) \propto f(p)\; g_w(p)^{k}\, \big(1 - g_w(p)\big)^{N_{\text{s}} - k}
  \label{eq:reach_posterior}
\end{equation}

A search result does not determine $p_{\text{fail}}$ without the power of the search. Neglecting the strength of a capable search underestimates reliability, as shown in Figure~\ref{fig:example_power}. Alternative likelihoods require additional knowledge of how failure arises, which could be informed by Equation~\ref{eq:total_var}. A mechanism such as that identified in Section~\ref{sect:example_robustness} would permit tests aimed at it by importance sampling (Equation~\ref{eq:is}), or a model $p_{\text{fail}}(z; \theta)$ updated by their results (Equation~\ref{eq:total_var}). Neither is demonstrated here.

\section{Conclusions}\label{sect:conc}

\begin{itemize}
  \item Policy on AI generally states what assurance should achieve, but not how to demonstrate it. Adversarial methods can provide part of this missing technical detail.

  \item Robustness, widely reported in the literature, generally only matters insofar as it informs reliability. A system operating consistently close to its limit can be less likely to fail than an erratic one with a larger margin.

  \item Adversarial methods contribute to this in four ways: finding, characterising, estimating and bounding failures. Estimation gives a probability of failure, and bounding limits it where the probability of operating outside the verified set is known. Finding and characterising identify failures and direct testing. Which can be applied depends on the characteristics of the system, not the type of model.

  \item Evidence (data) from any adversarial method is limited by the capability of the method that produced it, analogously to how the value of an inspection of physical assets is limited by the performance (sizing accuracy, probability of detection, etc.) of the sensing technology (Section~\ref{sect:impl_adv}).

  \item Explainability complements these methods: explanation reclassifies uncertainty, and testing reduces it (Section~\ref{sect:impl}). All such evidence is conditional on the specification and the disturbance distributions, and must be renewed as these change in operation.
\end{itemize}

\section*{Use of AI tools}

Claude (Anthropic) was used to assist with restructuring the analysis code and with checking that the values reported in the text match the code outputs. The authors reviewed all such changes and take full responsibility for the content of this paper.

\section*{Acknowledgments} \label{sect:ack}

This work was supported by The Alan Turing Institute under Lloyd’s Register Foundation grant ATI/100004. This work was funded by Lloyd’s Register Foundation. The Foundation is an independent global charity that supports research, innovation, and education to make the world a safer place. Its mission is to use the best evidence and insight to help the global community focus on tackling the world’s most pressing safety and risk challenges. The Foundation’s funding is primarily focused on ensuring that the safety of people remains at the heart of advances in data-centric engineering.

\bibliography{refs}

\end{document}